\documentclass[10pt,letterpaper,journal]{IEEEtran}
\usepackage[utf8]{inputenc}
\usepackage[T1]{fontenc}
\usepackage{amsmath,amssymb}
\usepackage{booktabs}
\usepackage{graphicx}
\usepackage{microtype}
\usepackage{xspace}
\usepackage{enumitem}
\usepackage{algorithm}
\usepackage{xcolor}
\usepackage{algpseudocode}
\usepackage{multirow}
\usepackage{cite}
\usepackage[hidelinks]{hyperref}

\providecommand{\subparagraph}{\paragraph*}
\graphicspath{{media/}}
\newcommand{\ExpOneRows}{756}
\newcommand{\ExpOneBlockMean}{95.21}
\newcommand{\ExpOneBlockGeNinetyFive}{12}
\newcommand{\ExpOneRandomBlockMean}{77.17}
\newcommand{\ExpOneRandomBlockWins}{16}
\newcommand{\ExpOneFixedHundredMean}{83.97}
\newcommand{\ExpOneFixedFourHundredMean}{83.37}
\newcommand{\ExpOneBlockFitScale}{57.5}
\newcommand{\ExpOneBlockFitExponent}{0.481}
\newcommand{\ExpOneTimeMean}{94.81}
\newcommand{\ExpOneJointMean}{90.17}
\newcommand{\ExpOneJointRandomMean}{72.65}
\newcommand{\ExpOneJointRandomDelta}{17.52}
\newcommand{\ExpOneJointMedian}{91.32}
\newcommand{\ExpOneTimeMeanMinutes}{31.11}
\newcommand{\ExpOneTimeRandomMean}{93.17}
\newcommand{\ExpOneCoefficientOls}{6}

\newcommand{\qcoord}{Q-COORD\xspace}
\newcommand{\mcquartz}{\textsc{MC-Quartz}\xspace}
\title{Q-COORD: Region-Parallel Quantum Circuit Optimization Framework for Distributed Quantum Computing}

\author{Shurong Shi\textsuperscript{*},
  Ningning Chen\textsuperscript{*}\textsuperscript{\textdagger},
  Wenjie Du,
  Tingyu Luo\textsuperscript{\textdagger},
  and Yuxin Deng\textsuperscript{\textdagger}\thanks{This work was supported by the National Key R\&D Program of China under Grant No. 2023YFA1009403, and partially supported by the National Natural Science Foundation of China under Grant Nos. 6240074026 and 62472175. }
\thanks{\textsuperscript{*}These authors contributed equally to this work.
\textsuperscript{\textdagger}Corresponding authors.}\thanks{Shurong Shi is with Shanghai Key Laboratory of Trustworthy Computing,
East China Normal University, Shanghai 200062, China
(e-mail: 51285902099@stu.ecnu.edu.cn).
ORCID: \href{https://orcid.org/0009-0000-9186-8347}{0009-0000-9186-8347}.}\thanks{Ningning Chen is with the School of Optical-Electrical and Computer Engineering,
University of Shanghai for Science and Technology, Shanghai 200093, China
(e-mail: nnchen168@163.com). ORCID: \href{https://orcid.org/0009-0006-8147-7602}{0009-0006-8147-7602}.}\thanks{Wenjie Du is with Shanghai Normal University, Shanghai 200234, China
(e-mail: wenjiedu@shnu.edu.cn). ORCID: \href{https://orcid.org/0009-0001-0388-2737}{0009-0001-0388-2737}.}\thanks{Tingyu Luo is with East China Normal University, Shanghai 200062, China,
and also with Huawei Technologies Co., Ltd., Shanghai 201718, China
(e-mail: listenwetnessluo@163.com).  ORCID: \href{https://orcid.org/0009-0004-4962-6183}{0009-0004-4962-6183}.}\thanks{Yuxin Deng is with the MoE Key Laboratory of Interdisciplinary Research of Computation and Economics,
Shanghai University of Finance and Economics, Shanghai 200433, China,
and also with Shanghai Key Laboratory of Trustworthy Computing,
East China Normal University, Shanghai 200062, China
(e-mail: yxdeng@msg.sufe.edu.cn). ORCID: \href{https://orcid.org/0000-0003-0753-418X}{0000-0003-0753-418X}.}}

\begin{document}
\maketitle
\bstctlcite{IEEEexample:BSTcontrol}
\begin{abstract}
Distributed quantum computing enables the execution of circuits that exceed the qubit capacity of a single quantum processor. However, efficiently reducing the weighted cost of local and remote gates remains challenging for large-scale quantum circuits. To address this challenge, we present Q-COORD, a region-parallel quantum circuit optimization framework. Q-COORD employs a three-stage progressive optimization strategy that reconstructs search regions as the circuit evolves, with regional searches running in parallel within each stage. The first stage provides uniform coverage by dividing the entire circuit into bounded regions. Current-boundary reconstruction then brings gates on opposite sides of updated region boundaries into shared search contexts to recover missed rewrite opportunities. Finally, remote-gate-centered windows focus the search on the remaining remote gates and their neighbors to further reduce communication costs. To balance optimization quality and search efficiency, Q-COORD employs empirically derived configuration rules that select region-size limits and nominal search-time parameters based on circuit size and structural width. We evaluate Q-COORD against \mcquartz on 18 circuits from six families, spanning 46–501 qubits. Q-COORD achieves a mean cost reduction of 26.8\% with a mean wall-clock time of 51.4 minutes, compared with 17.3\% for \mcquartz configured with a 24-hour search timeout. Q-COORD outperforms \mcquartz on all six circuits with at least 10,000 gates, with mean cost reductions of 22.5\% and 1.6\%, respectively.

\end{abstract}


\section{Introduction}
\label{introduction}
Quantum computing offers potential speedups over classical computing for problems such as integer factorization~\cite{shor1997polynomial} and unstructured search~\cite{grover1996search}. However, its practical capabilities remain limited by the number and quality of available qubits~\cite{preskill2018quantum}. Fabrication challenges~\cite{de2021materials} and control crosstalk~\cite{zhao2022quantum} make it difficult to integrate more qubits into a single quantum processing unit (QPU) while maintaining reliable control. Distributed quantum computing (DQC) addresses this scaling challenge by interconnecting multiple QPUs to execute quantum circuits collaboratively~\cite{smith2022scaling,main2025distributed}. Gates acting on qubits located on different QPUs, termed \emph{remote gates}, require communication that makes them more costly than local gates~\cite{wu2022autocomm}. Efficient distributed execution therefore requires joint optimization of local  gates and remote gate costs~\cite{luo2026dmaps}.

Quantum compilation translates algorithms into hardware-executable gate sequences, combining circuit optimization with qubit mapping and routing to reduce execution costs while satisfying hardware constraints~\cite{sivarajah2020tket}. Quantum circuit optimization applies transformation rules to gate sequences and searches for equivalent circuits with lower costs~\cite{nam2018automated}. Quartz~\cite{xu2022quartz} automatically generates and verifies such rules and uses them to guide circuit optimization. Building on Quartz, Liu et al.~\cite{liu2026dqc} develop a state-of-the-art framework for distributed quantum circuit optimization, referred to here as \mcquartz. It combines beam search with a mixed cost function that assigns higher costs to remote gates than to local  gates under a fixed qubit-to-QPU mapping, enabling joint optimization of computation and communication costs.

\begin{figure}[t]
    \centering
    \includegraphics[width=\columnwidth]{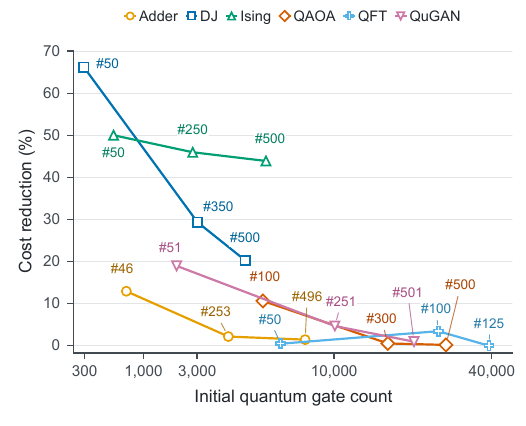}
    \caption{\mcquartz cost reduction with a 24-hour search timeout.
    Each point is one circuit; its \# label gives the qubit count.}
    \label{fig:mcquartz-scalability}
\end{figure}

However, the effectiveness of \mcquartz becomes limited as circuits grow in size. Its search operates on complete circuits: each state expansion requires rule matching, candidate circuit construction and cost evaluation, and maintenance of search information. As the numbers of qubits and gates increase, more potential rewrite locations and larger candidate circuits raise the computational cost of search. Figure~\ref{fig:mcquartz-scalability} illustrates the resulting optimization challenge using \mcquartz with a 24-hour search timeout. Among the six evaluated circuits containing at least 10,000 gates, cost reductions do not exceed 4.69\%, and four remain below 1\%. For the quantum approximate optimization algorithm (QAOA), the reduction rate decreases from 10.63\% to 0.20\% as the gate count increases from 5,350 to 26,750. These results motivate dividing large circuits into smaller regions to reduce the cost of individual search tasks and enable concurrent optimization.

Nevertheless, achieving both high efficiency and effective circuit-wide optimization requires addressing two challenges.

\textbf{Challenge 1: Regional optimization configuration.}
Small regions may exclude gate sequences needed for useful transformations, whereas large regions increase search overhead. Search time must likewise balance optimization gains against computational cost. Region-size limits and per-task search timeouts therefore need to account for circuit size and structure.

\textbf{Challenge 2: Rewrite opportunities across region boundaries.}
A fixed decomposition can split a gate sequence that matches an optimization rule across different regions, preventing independent regional searches from applying the rule. For example, two consecutive CNOT gates with the same control and target qubits cancel each other, but this cancellation cannot be performed within either region if a boundary separates them. In addition, the high execution cost of remote gates makes them important targets for focused search. Search regions therefore need to adapt as the circuit evolves to expose cross-boundary rewrite opportunities and further reduce circuit cost.

To address these challenges, we present \qcoord, a region-parallel quantum circuit optimization framework for DQC. To configure regional searches, \qcoord uses empirically derived rules to select a region-size limit and a nominal search-time parameter from the input gate count and structural width, measured as the average number of gates per layer. To recover missed rewrite opportunities, it employs three-stage progressive regional optimization. Uniform coverage first explores regions throughout the circuit; current-boundary reconstruction then exposes rewrites across region boundaries; and remote-gate-centered windows focus search on the remaining remote gates. Each subsequent stage constructs its regions from the preceding stage's optimized circuit, and regional searches within each stage run concurrently.

The main contributions of this paper are as follows:

\begin{itemize}[leftmargin=*]
    \item \textbf{A region-parallel optimization framework with empirical configuration.}
    We develop \qcoord for concurrent optimization of distributed quantum circuits and empirically derive rules for selecting region-size limits and nominal search-time parameters based on circuit size and structure. On the uniform-stage configuration grid, the selected configurations retain, on average, 90.17\% of each circuit’s best observed cost reduction, with a mean per-task search timeout of 31.11 minutes compared with the 60-minute reference.

    \item \textbf{Three-stage progressive regional optimization.}
    We design a three-stage workflow that combines uniform coverage, current-boundary reconstruction, and remote-gate-centered windows to recover rewrite opportunities as the circuit evolves. Compared with uniform regional search, this workflow improves the mean cost-reduction rate by 2.327 percentage points and removes 313 additional remote gates across 18 circuits, with comparable mean wall-clock time.

    \item \textbf{Evaluation of optimization quality and time efficiency.}
    We evaluate \qcoord against \mcquartz on 18 circuits from six families, spanning 46--501 qubits and up to 39,061 gates, under the same mapping, rewrite rules, and cost objective. With 64 workers, \qcoord achieves a mean cost reduction of 26.765\% in a mean wall-clock time of 51.40 minutes, compared with 17.344\% for \mcquartz configured with a 24-hour search timeout.
\end{itemize}

The rest of this paper is organized as follows.
Section~\ref{sec:background} outlines the related background. Afterward, we introduce the details of \qcoord in Section~\ref{sec:qcoord} and evaluate it in Section~\ref{sec:evaluation}. 
Finally, Section~\ref{sec:related_work} discusses related work and Section~\ref{sec:conclusion_future_work} concludes this paper.

\section{Background}
\label{sec:background}

\subsection{Distributed Quantum Computing}
\label{sec:distributed-quantum-computing}
Distributed quantum computing (DQC) combines multiple quantum processing units (QPUs) through quantum and classical communication~\cite{caleffi2024survey}. Modular architectures connect QPUs through interprocessor links~\cite{mckinney2023co}, and distributed compilers translate circuits into local and remote gates~\cite{ferrari2021compiler}. Shared entanglement supports state teleportation~\cite{bennett1993teleporting} and remote gates, including computation demonstrated across an optical link~\cite{main2025distributed}. We consider an ideal logical architecture with error-free gates and measurements, noise-free Bell pairs, full intra-QPU connectivity, and Bell-pair generation between any QPU pair. QPU capacities constrain data-qubit placement, and remote gates incur a uniform communication cost.

A mapping $P:\mathcal Q\rightarrow\{1,\ldots,K\}$ assigns logical qubits to $K$ QPUs. A gate is local if its operands occupy one QPU and remote if they span QPUs. For a gate $g$ with operand set $Q(g)$, we define the remote-gate indicator as
\begin{equation}
\chi(g;P)=\mathbf 1\!\left[\left|\{P(q):q\in Q(g)\}\right|>1\right],
\label{eq:remote-indicator}
\end{equation}
where $\mathcal Q$ is the logical-qubit set, $Q(g)$ contains the operands of gate $g$, and $\mathbf 1[\cdot]$ is the indicator function. Thus, $\chi(g;P)=1$ exactly when the operands occupy more than one QPU.
A single-qubit gate is local; a two-qubit gate on $q_i,q_j$ is remote exactly when $P(q_i)\neq P(q_j)$. Remote CNOT execution requires shared entanglement, local operations, and classical communication, introducing additional cost~\cite{eisert2000optimal}.

Constructing the qubit-to-QPU mapping can be formulated as a graph partitioning problem~\cite{liu2026dqc} or a hypergraph partitioning problem~\cite{andres2019automated}. Graph partitioning groups interacting vertices while minimizing cut edges~\cite{karypis1998fast}, whereas hypergraphs represent interactions involving multiple vertices through hyperedges. \mcquartz constructs an undirected interaction graph with logical qubits as vertices and two-qubit gate counts as edge weights. METIS~\cite{KARYPIS199896} partitions this graph by minimizing the weighted edge cut while balancing partition sizes. We adopt the same METIS-based initialization and resulting mapping $P$ for both optimizers and keep $P$ fixed during circuit optimization.

\subsection{Quantum Circuit Optimization}
\label{sec:equivalence-rewriting}
\label{sec:communication-aware-optimization}
Quantum circuits express computations through gates acting on logical qubits, with general operations synthesized into universal elementary gate sets~\cite{barenco1995elementary,shende2006synthesis}. Circuit optimization reduces gate count and depth within the compilation flow~\cite{svore2006layered}, improving resource efficiency on processors with gate errors and finite coherence times~\cite{preskill2018quantum}. We represent a circuit as a directed acyclic graph (DAG) $G=(V,E)$, where $V$ contains quantum-gate and parameter-expression nodes and $E$ contains dependency edges.

For a parameter valuation $\theta$, let $U_G(\theta)$ denote the circuit unitary. Circuits $G$ and $G'$ are equivalent, written $G'\equiv G$, if $U_{G'}(\theta)=e^{\mathrm{i}\phi(\theta)}U_G(\theta)$ for every admissible $\theta$, with a global phase independent of the quantum input state~\cite{xu2022quartz}. Here, $\phi(\theta)\in\mathbb R$ is the global phase angle, and both unitaries act on the same logical-qubit space. Equivalence rewriting replaces a matching subcircuit on the same logical wires and parameter bindings. Rules include algebraic identities such as gate cancellation and rotation merging~\cite{nam2018automated}. Quartz~\cite{xu2022quartz} generates equivalent circuit classes (ECCs) through small-circuit enumeration, verifies parameterized transformations using satisfiability modulo theories (SMT) solvers, and applies them in cost-guided search. We denote its verified rule library by $\mathcal X$.

For DQC, the fixed mapping $P$ determines which gates incur additional communication cost. Communication-aware circuit optimization therefore assigns different costs to local and remote gates. Following \mcquartz~\cite{liu2026dqc}, let $N(G)$, $N_{\mathrm r}(G;P)$, and $N_{\mathrm l}(G;P)$ count total, remote, and local  gates, excluding input and parameter-expression nodes. The objective is
\begin{equation}
\begin{aligned}
C(G;P)&=N(G)+\lambda N_{\mathrm r}(G;P)\\
      &=N_{\mathrm l}(G;P)+(1+\lambda)N_{\mathrm r}(G;P),
\end{aligned}
\label{eq:mixed-cost}
\end{equation}
where $C(G;P)$ is the weighted circuit cost and $\lambda\geq0$ is the additional remote-gate cost relative to a unit-cost local gate.

We adopt $\lambda=25$ from \mcquartz~\cite{liu2026dqc}, whose Cat-Comm accounting uses AutoComm's timing parameters~\cite{wu2022autocomm}: one Bell-pair preparation, three local operations, and two measurements contribute $12+3+2\times5=25$ additional cost units. Local and remote gates therefore contribute 1 and 26 units, respectively. Under fixed $P$, the objective is additive over gates; we write $C(G)$ when $P$ is understood.

Given an input circuit $G_0$, mapping $P$, and rule library $\mathcal X$, the optimization task is to find an equivalent circuit $G_{\mathrm{out}}\equiv G_0$ with lower $C(G_{\mathrm{out}};P)$ through equivalence-preserving rewrites.

\section{Q-COORD: Region-Parallel Quantum Circuit Optimization Framework}
\label{sec:qcoord}
This section presents Q-COORD, a region-parallel quantum circuit optimization framework comprising three components. Regional optimization configuration selects region-size limits and nominal search-time parameters based on input circuit characteristics (Section~\ref{sec:static-configuration}). Progressive regional optimization reconstructs search regions as the circuit evolves to expose additional rewrite opportunities (Section~\ref{sec:progressive-optimization}). Parallel execution and composition optimize these regions concurrently and integrate their results into an updated circuit (Section~\ref{sec:region-optimization}).

\subsection{Overview of \qcoord}
\label{sec:qcoord-overview}
\begin{figure*}[t]
\centering
\includegraphics[width=\textwidth]{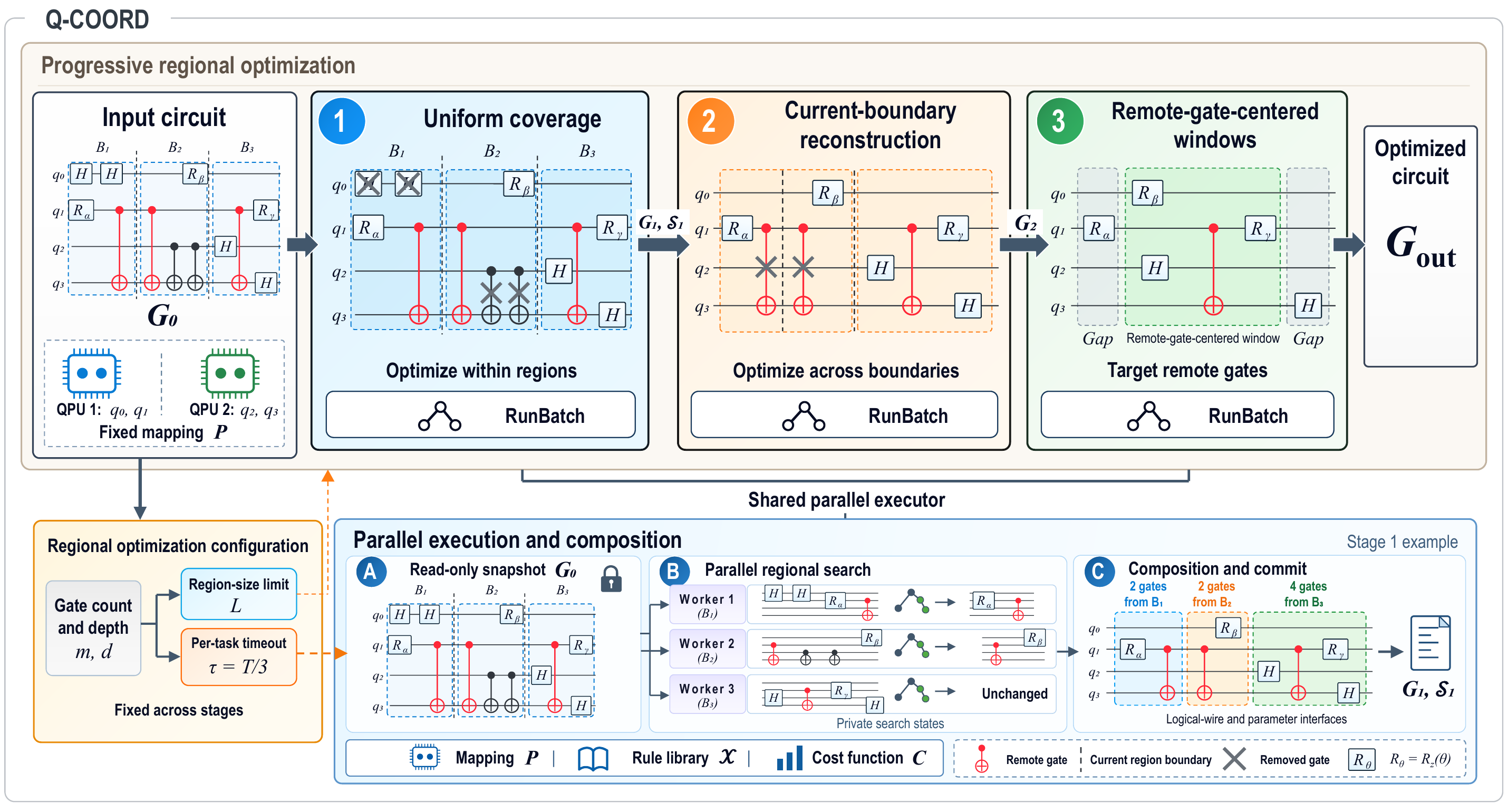}
\caption{\qcoord workflow. The upper panel follows one circuit through three stages. The lower-right panel shows how the executor searches regions $B_1$--$B_3$ in parallel and combines their results in stage~1.}
\label{fig:qcoord-integrated-overview}
\end{figure*}

As illustrated in Figure~\ref{fig:qcoord-integrated-overview}, \qcoord comprises three components: regional optimization configuration, progressive regional optimization, and parallel execution and composition.

\textbf{Regional optimization configuration.} Before optimization begins, the framework selects a region-size limit $L$ and a nominal search-time parameter $T$ from the input circuit's gate count and depth (Section~\ref{sec:static-configuration}). These parameters control the amount of rewriting context available to each regional search and the time allocated to exploring it. Both parameters remain fixed throughout optimization, with a per-task search timeout of $T/3$ in the three-stage pipeline.

\textbf{Progressive regional optimization.} The circuit then passes through three stages (Section~\ref{sec:progressive-optimization}). Uniform coverage first explores bounded regions across the entire circuit. Current-boundary reconstruction next brings gates on opposite sides of the updated region boundaries into shared search contexts, exposing opportunities missed by the initial decomposition. Finally, remote-gate-centered windows focus on the remaining remote gates and their neighboring gates. Each subsequent stage constructs its regions from the circuit produced by the preceding stage, so the search contexts follow the circuit as rewriting proceeds. For illustration, we set $L=4$ in Figure~\ref{fig:qcoord-integrated-overview} to divide the 12 gates of the input circuit $G_0$ into three regions. Stage~1 cancels two Hadamard ($H$) gates in $B_1$ and two local CNOTs in $B_2$, producing $G_1$. The region summaries $\mathcal S_1$ record which gates in $G_1$ belong to each region. Stage~2 uses these summaries to locate the updated boundaries and cancels the two remote CNOTs on opposite sides of the boundary between $B_1$ and $B_2$, producing $G_2$. Stage~3 centers a window on the remaining remote CNOT in $G_2$ and returns the optimized circuit $G_{\mathrm{out}}$.

\textbf{Parallel execution and composition.} All three stages use the same parallel regional executor, \textsc{RunBatch} (Section~\ref{sec:region-optimization}). Regional search tasks are distributed across classical workers, allowing multiple regions to be optimized simultaneously. Each worker maintains a private search state on a common read-only circuit snapshot, using the same mapping, rewrite rules, and cost objective. Concurrent execution distributes the search workload across workers to reduce elapsed search time within each stage. The executor then composes compatible cost-reducing replacements through consistent logical-wire and parameter interfaces and retains the region correspondence needed for subsequent reconstruction.

\subsection{Regional Optimization Configuration}
\label{sec:static-configuration}
Regional search requires choosing both the amount of rewriting context and the time spent exploring it. Small regions reduce the work of individual search operations but may separate gates needed for useful rewrites. Larger regions expose more context while making each search more expensive. The task timeout determines how extensively that context is explored. We therefore select the region-size limit first to provide a productive search context, and then select a nominal search-time parameter that balances the improvement obtained within that context against the time allocated to search. Both choices are made from the input circuit before optimization begins.

For an input circuit $G_0$ with $m=N(G_0)>0$ quantum gates and unit-duration DAG depth $d>0$, we use $A=m/d$, the average number of gates per layer, to characterize structural width. In a wide circuit, a fixed gate count may be distributed over many logical wires, leaving only short sequences on each wire. Width therefore provides a circuit-level indicator of the context that a region should accommodate, while gate count alone does not distinguish long, narrow circuits from shallow, wide ones. We calibrate the regional optimization configuration rules using the single-stage uniform-search measurements in Section~\ref{sec:exp1-block-fitting}. The candidate region-size limits are $\mathcal L=\{50,100,200,400,600,800,1000\}$ quantum gates, and the candidate task timeouts are $\mathcal T=\{10,20,30,40,50,60\}$ minutes. Let $\Delta C_i(L,t)$ denote the input-minus-output cost under Equation~\eqref{eq:mixed-cost} for circuit $i$ with region-size limit $L$ and task timeout $t$.  The index $i=1,\ldots,18$ identifies calibration circuits, with input descriptors $m_i$, $d_i$, and $A_i=m_i/d_i$.

\paragraph{Selecting the region-size limit}
We seek a rule that gives wider circuits more rewriting context per region without making the limit proportional to the total gate count. We model the limit as $L_p=a(1+A)^b$, where $a$ sets the scale and $b$ determines how strongly the predicted limit depends on structural width. The additive constant retains a baseline context for narrow circuits. This two-parameter form allows the measurements to determine whether the required context grows sublinearly or more rapidly with width.

For each circuit, the fitting target $\ell_i$ is the smallest candidate region-size limit that attains the highest cost reduction anywhere in its configuration grid. We estimate $a$ and $b$ by least squares in logarithmic space:
\begin{equation}
\min_{a>0,\,b\in\mathbb R}
\sum_{i=1}^{18}\left[\ln\ell_i-\ln a-b\ln(1+A_i)\right]^2,
\label{eq:exp1-size-fit}
\end{equation}
where $\ell_i\in\mathcal L$ is the target limit defined above, and $\ln$ denotes the natural logarithm.

Logarithmic residuals measure proportional size errors, so the fit accounts for small and large target regions on the same relative scale. The fitted relation is approximately $\ExpOneBlockFitScale(1+A)^{\ExpOneBlockFitExponent}$. Its exponent is close to one half, suggesting a square-root rule. We simplify the coefficient to 50, the base scale of the candidate grid, obtaining
\begin{equation}
L_p=50\sqrt{1+A},
\label{eq:exp1-block-discrete}
\end{equation}
where $L_p$ is the predicted region-size limit in quantum gates and $A=m/d$ is the input average gates per layer.
The selected limit $L\in\mathcal L$ is the candidate nearest to $L_p$ in logarithmic distance. 

\paragraph{Selection of the nominal search-time parameter}
Once the region-size limit is selected, the time rule targets most of the improvement available at that size rather than the longest possible search. For each circuit, we first obtain the best measured reduction at $L_i$ and then identify the earliest tested task timeout attaining 95\% of that reduction:
\begin{equation}
t_i=\min\left\{t\in\mathcal T:
\Delta C_i(L_i,t)\geq
0.95\max_{z\in\mathcal T}\Delta C_i(L_i,z)\right\},
\label{eq:exp1-time-target}
\end{equation}
where $L_i$ is selected by the size rule and $t_i$ is the corresponding 95\% target task timeout in minutes.

The 95\% threshold defines the desired balance between search time and optimization benefit: it permits a small loss in reduction to avoid spending additional time on the final few percent. The two calibration targets therefore serve complementary purposes. Size selection identifies a context capable of high improvement, whereas timeout selection seeks an economical amount of exploration within that context.

To predict the nominal search-time parameter, we combine input size and structural width. Gate count distinguishes circuits of similar width but different overall scale, while width reflects the context demand captured by the size rule. We combine these two descriptors through their geometric mean and apply a logarithm to keep the time allocation from growing directly with either descriptor:
\begin{equation}
x_i=\ln\sqrt{m_iA_i}
=\tfrac12(\ln m_i+\ln A_i)
=\ln(m_i/\sqrt{d_i}),
\label{eq:exp1-time-feature}
\end{equation}
where $x_i$ combines circuit size and structural width, with $A_i=m_i/d_i$.

This feature gives size and width equal weight in logarithmic space. We predict the parameter by scaling $x_i$ with a single coefficient $k$, with the candidate grid supplying the minimum allocation. A zero-intercept least-squares fit to $t_i$ gives $k=\sum_{i=1}^{18} x_it_i/\sum_{i=1}^{18} x_i^2\simeq\ExpOneCoefficientOls$ minutes. Rounding $k$ to $6\,\mathrm{min}$ yields
\begin{equation}
T_p=(6\ \mathrm{min})\ln(m/\sqrt d),
\label{eq:exp1-time-rule}
\end{equation}
where $T_p$ is the continuous prediction of the nominal search-time parameter in minutes.
The selected nominal search-time parameter $T\in\mathcal T$ is the nearest candidate in minutes. For fixed $m$, both $L_p$ and $T_p$ increase as $d$ decreases, although the selected values $L$ and $T$ may remain unchanged. For fixed $A$, $T_p$ increases logarithmically with $m$.

Both selections choose the smaller candidate in a tie and the nearest endpoint for an out-of-range prediction. The pipeline selects $L$ and $T$ once from the input circuit and retains them throughout optimization. As described in Section~\ref{sec:three-stage-workflow}, the three stages each use a per-task search timeout of $T/3$; elapsed time also depends on the number of tasks and their scheduling across workers.

\subsection{Progressive Regional Optimization}
\label{sec:progressive-optimization}

\subsubsection{Region Construction Schemes}
\label{sec:region-construction}
\label{sec:constructor-details}
The selected region-size limit controls how much context each search can explore, while region placement determines which gates can be rewritten together. A useful rewrite requires its participating gates to be available within a common search region. A fixed decomposition can separate these gates, and the deletions and insertions produced by regional search change the contexts available for subsequent optimization. Region construction must therefore provide circuit-wide coverage while exposing additional gate combinations as the circuit evolves.

We use three complementary region-construction schemes to address these requirements. Uniform coverage distributes search across the entire circuit; current-boundary reconstruction brings gates separated by earlier cuts into shared contexts; and remote-gate-centered windows organize context around the remaining communication-weighted operations. 

All three schemes operate on a topologically ordered sequence of quantum gates, denoted by $\mathbf g=(g_0,\ldots,g_{m-1})$, where $m=N(G)=|\mathbf g|$ is the current gate count. A region is a consecutive slice $\mathbf g[a:b]$, with inclusive endpoints $a$ and $b$, and $\mathcal B$ denotes the ordered list of regions. The shared region-size limit $L$ bounds the number of quantum gates in each region and remains fixed across stages. Gate identities and logical-qubit operands are retained, and the fixed mapping $P$ determines whether a gate is remote through $\chi(g;P)$, as defined in Section~\ref{sec:distributed-quantum-computing}.

\paragraph{Construction Scheme 1: Uniform Coverage}
\subparagraph{Design rationale} Uniform coverage divides the gate sequence into consecutive regions of $L$ gates each, except that the last region may contain fewer gates. Local simplifications can occur throughout the gate sequence. Uniform construction includes these opportunities in the initial search by assigning every quantum gate to a region. Grouping consecutive gates in topological order provides a simple decomposition into independent search tasks whose results form the starting point for subsequent reconstruction. 

Algorithm~\ref{alg:fixed-size-blocks} summarizes the procedure for uniform coverage. Algorithm~\ref{alg:fixed-size-blocks} first obtains the quantum-gate sequence and initializes the region list and its starting position (lines~\ref{line:uniform:1}--\ref{line:uniform:2}). It then advances through the sequence, appending up to $L$ gates at a time (lines~\ref{line:uniform:3}--\ref{line:uniform:7}). The minimum in line~\ref{line:uniform:4} retains the final short group while keeping its endpoint within the circuit. The returned list (line~\ref{line:uniform:8}) contains $\lceil m/L\rceil$ disjoint regions and covers every quantum gate exactly once. Each task thus receives a bounded portion of the circuit to explore. A cut can, however, separate gates needed for the same rewrite, motivating the reconstruction of search contexts across these cuts after the first-stage rewrites have been committed.

\begin{algorithm}[t]
\caption{Uniform region construction}
\label{alg:fixed-size-blocks}
\begin{algorithmic}[1]
\Require DAG $G$, positive integer region-size limit $L$
\Ensure ordered region list $\mathcal B$
\State $\mathbf g\gets$ quantum gates of $G$ in topological order\label{line:uniform:1}
\State $\mathcal B\gets[\,]$, $a\gets0$, $m\gets|\mathbf g|$\label{line:uniform:2}
\While{$a<m$}\label{line:uniform:3}
    \State $b\gets\min(a+L-1,m-1)$\label{line:uniform:4}
    \State append $\mathbf g[a:b]$ to $\mathcal B$\label{line:uniform:5}
    \State $a\gets b+1$\label{line:uniform:6}
\EndWhile\label{line:uniform:7}
\State \Return $\mathcal B$\label{line:uniform:8}
\end{algorithmic}
\end{algorithm}

\paragraph{Construction Scheme 2: Current-Boundary Reconstruction}
\label{sec:boundary-reconstruction}
\subparagraph{Design rationale} Current-boundary reconstruction forms new regions across the updated region boundaries, bringing gates from both sides together. Uniform search explores each region independently, so its cuts can separate gates that must be rewritten together. For example, two consecutive CNOTs with the same control and target cannot be canceled by either task if they lie in different regions. Additional search within the same regions leaves this separation intact. Boundary reconstruction makes these gate combinations available to a subsequent search by gathering gates from both sides of a cut into a common context. 

The scheme takes the current circuit and the ordered region list $\mathcal B_c$ recovered from the preceding stage's summaries. These summaries associate surviving and replacement gates with their originating regions, providing the membership information needed to locate current cuts. 

\begin{algorithm}[t]
\caption{Current-boundary region construction}
\label{alg:boundary-reconstruction}
\begin{algorithmic}[1]
\Require current DAG $G$, current region list $\mathcal B_c$
\Require positive integer region-size limit $L$
\Ensure reconstructed region list $\mathcal B$
\State $\mathbf g\gets$ region-stable quantum-gate order of $G$ under $\mathcal B_c$\label{line:boundary:1}
\State $m\gets|\mathbf g|$\label{line:boundary:2}
\State $\mathcal R\gets[\,]$, $r\gets\max(1,\lfloor L/2\rfloor)$\label{line:boundary:3}
\For{$i\gets1$ \textbf{to} $|\mathcal B_c|-1$}\label{line:boundary:4}
    \State $c\gets\Call{LocateBoundary}{i,\mathcal B_c,\mathbf g}$\label{line:boundary:5}
    \If{$c$ is available}\label{line:boundary:6}
        \State append $[\max(0,c{-}r),\min(m{-}1,c{+}r{-}1)]$ to~$\mathcal R$\label{line:boundary:7}
    \EndIf\label{line:boundary:8}
\EndFor\label{line:boundary:9}
\State $\mathcal R\gets\Call{MergeIntervals}{\mathcal R}$\label{line:boundary:10}
\State $\mathcal R\gets\Call{SplitAndPad}{\mathcal R,m,L}$\label{line:boundary:11}
\State $\mathcal B\gets$ the ordered list of $\mathbf g[a:b]$ for $[a,b]\in\mathcal R$\label{line:boundary:12}
\State \Return $\mathcal B$\label{line:boundary:13}
\end{algorithmic}
\end{algorithm}

Algorithm~\ref{alg:boundary-reconstruction} uses this information to construct an interval around each cut and adjusts the resulting intervals to the shared region-size limit. To place the reconstruction intervals on the updated circuit, lines~\ref{line:boundary:1}--\ref{line:boundary:3} establish the gate sequence, initialize the interval list $\mathcal R$, and set the radius $r$ to approximately half the region-size limit. The region-stable order respects circuit dependencies while preferring the preceding region order and the recorded gate order within each region. Lines~\ref{line:boundary:4}--\ref{line:boundary:9} traverse adjacent regions and collect intervals around their current cuts. In line~\ref{line:boundary:5}, \textsc{LocateBoundary} obtains the position $a$ of the last gate in the left region and the position $b$ of the first gate in the right region, and returns
\begin{equation}
c=\left\lfloor\frac{a+b+1}{2}\right\rfloor,
\label{eq:adjacent-boundary-center}
\end{equation}
where $c$ is the boundary center in the current gate sequence; $a$ and $b$ locate the last gate of the left region and the first gate of the right region, respectively.
Thus, a cut between consecutive gates is centered on the first gate to its right. If one adjacent region has become empty, the routine uses the first gate of the right region or the position immediately after the last gate of the left region, clipped to the gate sequence. If both are empty, it applies the same localization rule to the remaining gates in the regions before and after the cut. Each available center yields $[c-r,c+r-1]$, clipped at the circuit ends (lines~\ref{line:boundary:6}--\ref{line:boundary:9}). The candidate intervals may overlap or provide different amounts of context. Lines~\ref{line:boundary:10}--\ref{line:boundary:11} organize them into disjoint regions of at most $L$ gates: merging consolidates overlapping contexts, splitting bounds each search problem, and padding supplies additional context for short tails. \textsc{MergeIntervals} sorts intervals by their starting positions and merges overlaps; adjacent intervals with no shared gate remain separate. \textsc{SplitAndPad} then scans the merged intervals from left to right and splits long intervals into consecutive groups of $L$ gates. A short tail is extended to the right to reach $L$ gates when enough gates remain in the circuit. If that extension reaches the next interval, the unfinished tail and that interval are processed together before splitting resumes. Previously emitted groups remain unchanged, and a short tail at the circuit end is retained. Finally, lines~\ref{line:boundary:12}--\ref{line:boundary:13} extract the corresponding gate sequences and return the reconstructed regions.

\paragraph{Construction Scheme 3: Remote-Gate-Centered Windows}
\label{sec:remote-centered}
\subparagraph{Design rationale} Remote-gate-centered construction places windows around the remaining remote gates, including neighboring gates as search context. Uniform coverage and boundary reconstruction organize search contexts around gate counts and region boundaries. These criteria can leave a remaining remote gate separated from neighboring gates needed for a useful rewrite. Because remote gates incur an additional penalty in Equation~\eqref{eq:mixed-cost}, their neighborhoods are particularly relevant to the remaining circuit cost. The remote-gate scheme aligns region placement with this weighted objective by centering windows on the current positions of remote gates.

Each window retains neighboring local  gates because reducing remote gates can require transformations involving both local and remote gates. The resulting context allows a regional search to explore changes to the surrounding gate sequence together with the remote gate. The complete pipeline also includes supplemental regions in sufficiently large gaps between the focused windows, retaining opportunities for local simplification elsewhere.

\begin{algorithm}[t]
\caption{Remote-gate-centered region construction}
\label{alg:remote-centered}
\begin{algorithmic}[1]
\Require DAG $G$, QPU mapping $P$, positive integer region-size limit $L$
\Require gap-filling flag \texttt{fill\_gaps}
\Ensure ordered region list $\mathcal B$
\State $\mathbf g\gets$ quantum gates of $G$ in topological order\label{line:remote:1}
\State $\mathcal R\gets[\,]$, $m\gets|\mathbf g|$\label{line:remote:2}
\State $(h_L,h_R)\gets(\lfloor L/2\rfloor,\lfloor(L-1)/2\rfloor)$\label{line:remote:3}
\ForAll{$g_k$ in $\mathbf g$ with $\chi(g_k;P)=1$}\label{line:remote:4}
    \State append $[\max(0,k-h_L),\min(m-1,k+h_R)]$ to $\mathcal R$\label{line:remote:5}
\EndFor\label{line:remote:6}
\State $\mathcal R\gets\Call{MergeIntervals}{\mathcal R}$\label{line:remote:7}
\State $\mathcal R\gets\Call{SplitAndPad}{\mathcal R,m,L}$\label{line:remote:8}
\State $\mathcal B\gets$ the ordered list of $\mathbf g[a:b]$ for $[a,b]\in\mathcal R$\label{line:remote:9}
\If{\texttt{fill\_gaps}}\label{line:remote:10}
    \State $L_g\gets\max(1,\lceil L/4\rceil)$\label{line:remote:11}
    \State append all regions from $\Call{FillGaps}{\mathbf g,\mathcal B,L,L_g}$ to $\mathcal B$\label{line:remote:12}
\EndIf\label{line:remote:13}
\State sort $\mathcal B$ by starting and then ending gate position\label{line:remote:14}
\State \Return $\mathcal B$\label{line:remote:15}
\end{algorithmic}
\end{algorithm}

Algorithm~\ref{alg:remote-centered} first obtains the current quantum-gate sequence and initializes the window list and its left and right extents (lines~\ref{line:remote:1}--\ref{line:remote:3}). It then identifies remote gates under $P$ and places a window around each gate $g_k$, bringing the gate and its surrounding sequence into the candidate context (lines~\ref{line:remote:4}--\ref{line:remote:6}). The window contains $h_L$ gates to its left, the gate itself, and $h_R$ gates to its right, for a total of $L$ gates before clipping at the circuit ends. For even $L$, one additional neighboring gate is taken from the left. All positions refer to the same quantum-gate sequence used to construct the windows. Lines~\ref{line:remote:7}--\ref{line:remote:9} merge overlapping windows, apply the shared splitting and padding procedure, and extract the resulting gate sequences. Merging combines the neighborhoods of nearby remote gates into a common interval, while splitting bounds each regional search by $L$. Padding supplies additional context for short tails using the subsequent gates in the circuit. Local gate reductions also contribute to the weighted objective, motivating supplemental search in portions of the circuit left outside the focused windows. Lines~\ref{line:remote:10}--\ref{line:remote:13} optionally add regions in these uncovered portions. The threshold $L_g=\max(1,\lceil L/4\rceil)$ sets the minimum size of a supplemental task. \textsc{FillGaps} scans the uncovered portions of $\mathbf g$ after window merging, splitting, and padding. It divides each eligible gap into groups of $L$ gates and retains a residual group only when it contains at least $L_g$ gates; smaller gaps are skipped. The routine returns only these supplemental regions, which are appended to the window regions. The complete pipeline enables this step, combining windows around costly interactions with additional regions for local simplification. Finally, lines~\ref{line:remote:14}--\ref{line:remote:15} order all regions by their gate positions and return the list.

\subsubsection{Three-Stage Optimization Workflow}
\label{sec:three-stage-workflow}
\label{sec:adopted-staged-optimization}
Algorithm~\ref{alg:adopted-three-stage} applies the three region-construction schemes in sequence (Figure~\ref{fig:qcoord-integrated-overview}). At each stage, \textsc{RunBatch} searches regions in parallel on a read-only circuit snapshot and commits compatible cost-reducing replacements before the next stage begins (Section~\ref{sec:region-optimization}).

Uniform coverage first optimizes regions throughout $G_0$, yielding the circuit $G_1$ and region summaries $\mathcal S_1$ (lines~\ref{line:pipeline:1}--\ref{line:pipeline:3}). To expose rewrites split by the initial cuts, \textsc{Restore} uses $\mathcal S_1$ to locate the updated boundaries in $G_1$. The second stage searches across those boundaries and produces $G_2$ (lines~\ref{line:pipeline:4}--\ref{line:pipeline:6}). The final stage centers windows on the remote gates remaining in $G_2$ under mapping $P$, adds regions in sufficiently large gaps, and returns the optimized circuit $G_{\mathrm{out}}$ (lines~\ref{line:pipeline:7}--\ref{line:pipeline:9}).

For $S>0$ stages, the nominal search-time parameter $T$ gives a per-task timeout of
\begin{equation}
\tau_s=T/S,\qquad s=1,\ldots,S,
\label{eq:stage-budget}
\end{equation}
in minutes. Each task in the three-stage workflow therefore receives a timeout of $T/3$.

\begin{algorithm}[t]
\caption{Three-stage regional optimization}
\label{alg:adopted-three-stage}
\begin{algorithmic}[1]
\Require initial graph $G_0$, mapping $P$, rule library $\mathcal X$
\Require cost~$C$, worker count~$w$, region-size limit~$L$
\Require nominal search-time parameter~$T$
\Ensure output graph $G_{\mathrm{out}}$
\State $G\gets G_0$, $\tau\gets T/3$\label{line:pipeline:1}
\State $\mathcal B\gets\Call{Uniform}{G,L}$\label{line:pipeline:2}
\State $(G,\mathcal S)\gets\Call{RunBatch}{G,\mathcal B,\tau,w,P,\mathcal X,C}$\label{line:pipeline:3}
\State $\mathcal B_c\gets\Call{Restore}{G,\mathcal S}$\label{line:pipeline:4}
\State $\mathcal B\gets\Call{Boundary}{G,\mathcal B_c,L}$\label{line:pipeline:5}
\State $(G,\mathcal S)\gets\Call{RunBatch}{G,\mathcal B,\tau,w,P,\mathcal X,C}$\label{line:pipeline:6}
\State $\mathcal B\gets\Call{Remote}{G,P,L,\mathrm{true}}$\label{line:pipeline:7}
\State $(G_{\mathrm{out}},\mathcal S)\gets\Call{RunBatch}{G,\mathcal B,\tau,w,P,\mathcal X,C}$\label{line:pipeline:8}
\State \Return $G_{\mathrm{out}}$\label{line:pipeline:9}
\end{algorithmic}
\end{algorithm}

\subsection{Parallel Execution and Composition}
\label{sec:region-optimization}
\label{sec:parallel-region-scheduling}
All three stages use the same executor, \textsc{RunBatch}, to search their constructed regions in parallel and compose the results into an updated circuit. Within each stage, regional searches operate on a common read-only snapshot, and their compatible improving replacements are composed before the next stage begins.

\paragraph{Parallel regional search}
\label{sec:region-task}
Regional tasks are distributed across classical workers, using the same qubit-to-QPU mapping, rewrite rules, and cost objective. Each worker maintains a private search state and explores equivalent implementations of its assigned region within the task timeout of $T/3$. The shared circuit snapshot remains unchanged during these searches. Smaller regional graphs reduce the work required for individual search operations, while concurrent execution distributes the tasks across workers to reduce elapsed optimization time.

\paragraph{Search cost bound}
Regional search permits temporary cost increases to explore rewrite sequences that first add gates before reaching a lower-cost implementation. Let $G$ denote the circuit snapshot at the beginning of the current stage. Let $C_r$ denote the initial working-graph cost, including read-only interface anchors, and let $C_f=C(G;P)$ denote the stage-input circuit cost. The maximum intermediate cost is
\begin{equation}
\begin{aligned}
u&=\max\bigl(3,\lceil0.10C_r\rceil\bigr),\\
v&=\lceil0.05C_f\rceil,\\
C_m&=C_r+\min(u,v),
\end{aligned}
\label{eq:default-cost-bound}
\end{equation}
where $u$ and $v$ are the regional and full-circuit allowances, and $C_m$ is the maximum intermediate working-graph cost. All quantities use the gate weights of Equation~\eqref{eq:mixed-cost}; input and parameter-expression nodes contribute no cost.

The regional allowance $u$ is approximately 10\% of the initial working-graph cost, with a minimum of three cost units to support short sequences of temporary gate insertions. The full-circuit allowance $v$ caps each task's permitted increase at approximately 5\% of the stage-input cost. Taking their minimum combines an allowance adapted to the region's scale with a ceiling based on the whole circuit. 

\paragraph{Result composition and commit}
After the parallel searches complete, the executor combines compatible cost-reducing replacements and reconnects them to the surrounding circuit through their logical-wire and parameter interfaces. Interface reconstruction preserves the logical-wire identities and parameter bindings of the corresponding stage-input regions. Regions without an accepted improving replacement retain their stage-input implementations.

Composition produces the committed circuit together with region summaries that record current gate membership and boundary correspondence. These summaries associate surviving and replacement gates with their originating regions, providing the information needed to recover current region boundaries. The next stage constructs its search contexts only after the current stage's results have been composed, ensuring that subsequent regional construction operates on the updated circuit.

\section{Evaluation}
\label{sec:evaluation}
\subsection{Experiment Setup}
\label{sec:experimental-setup}
\noindent\textbf{\textit{Questions.}} Our experiments were designed to answer the following research questions:
\begin{itemize}[leftmargin=2em, labelsep=0.5em, topsep=2pt, noitemsep]
\item How does regional optimization configuration affect quantum circuit optimization efficiency?
\item How efficient is the progressive optimization strategy?
\item How does \qcoord compare with the state-of-the-art quantum circuit optimization algorithm for DQC?

\end{itemize}
\paragraph{Platforms}
All experiments were conducted on an Ubuntu 24.04.2 LTS workstation with an AMD Ryzen Threadripper 3970X processor (32 physical cores and 64 logical threads) and 128 GB of RAM. Q-COORD was implemented in C++17, built with CMake 3.28.3 and GCC 13.3.0 (-O3), and configured with up to 64 worker threads and fixed qubit-to-QPU mappings generated using METIS 5.2.1.

\paragraph{Benchmarks}
The benchmark contains 18 circuits from six families: Adder, Deutsch--Jozsa (DJ), Ising, the quantum approximate optimization algorithm (QAOA), the quantum Fourier transform (QFT), and quantum generative adversarial network (QuGAN) circuits. 
These families cover arithmetic, quantum algorithms, physical simulation, and quantum machine learning. 
 
Table~\ref{tab:benchmark-overview} lists the circuit dimensions and the QPU count for each fixed mapping. $n$ denotes the number of logical qubits, and $K$ is the number of QPUs in the fixed mapping: $K=2$ for $n<250$, $K=4$ for $250\le n<450$, and $K=6$ for $n\ge450$. The structural width $A=m/d$ is the average number of gates per layer. The inputs span 46--501 qubits, 296--39,061 quantum gates, and structural widths of 2.53--366.27. Their structural diversity is particularly relevant to regional search. 

\begin{table}[!t]
\centering
\normalsize
\setlength{\tabcolsep}{2pt}
\renewcommand{\arraystretch}{0.95}
\caption{Benchmark circuits and QPU counts ($K$)}
\label{tab:benchmark-overview}
\begin{tabular*}{\columnwidth}{@{\extracolsep{\fill}}lrrrrr@{}}
\toprule
Family & Qubits ($n$) & Gates ($m$) & Depth ($d$) & Width ($A$) & $K$ \\
\midrule
\multirow{3}{*}{Adder} & 46 & 706 & 279 & 2.53 & 2 \\
 & 253 & 3,949 & 1,314 & 3.01 & 4 \\
 & 496 & 7,756 & 2,529 & 3.07 & 6 \\
\midrule
\multirow{3}{*}{DJ} & 50 & 296 & 58 & 5.10 & 2 \\
 & 350 & 3,010 & 363 & 8.29 & 4 \\
 & 500 & 4,576 & 512 & 8.94 & 6 \\
\midrule
\multirow{3}{*}{Ising} & 50 & 544 & 15 & 36.27 & 2 \\
 & 250 & 2,744 & 15 & 182.93 & 4 \\
 & 500 & 5,494 & 15 & 366.27 & 6 \\
\midrule
\multirow{3}{*}{QuGAN} & 51 & 1,973 & 530 & 3.72 & 2 \\
 & 251 & 10,073 & 2,630 & 3.83 & 4 \\
 & 501 & 20,198 & 5,255 & 3.84 & 6 \\
\midrule
\multirow{3}{*}{QAOA} & 100 & 5,350 & 1,807 & 2.96 & 2 \\
 & 300 & 16,050 & 5,407 & 2.97 & 4 \\
 & 500 & 26,750 & 9,007 & 2.97 & 6 \\
\midrule
\multirow{3}{*}{QFT} & 50 & 6,250 & 394 & 15.86 & 2 \\
 & 100 & 25,000 & 794 & 31.49 & 2 \\
 & 125 & 39,061 & 992 & 39.38 & 2 \\
\bottomrule
\end{tabular*}
\end{table}

\paragraph{Algorithm Settings}
\qcoord uses 64 workers, the Nam gate set $\{H,X,R_z,\mathrm{CNOT}\}$~\cite{nam2018automated}, and the equivalence rules and search kernel of Quartz~\cite{xu2022quartz}. The shared rule library is generated by Quartz from Nam circuits with at most three qubits and six quantum gates. It contains 4,040 equivalent circuit classes, from which the rule loader constructs 8,941 directed rewrite rules.  
In RQ2 and RQ3, we select the region-size limit $L$ and nominal search-time parameter $T$ once for each input circuit using the regional optimization configuration rules in Section~\ref{sec:static-configuration}.

\paragraph{Metrics}
We evaluate optimization quality primarily through the reduction in circuit cost. The overall cost reduction is derived from two components: the reduction in total quantum gates ($\Delta N$) and the reduction in remote gates ($\Delta N_{\mathrm r}$).  As detailed in Section~\ref{sec:communication-aware-optimization}, our communication-aware objective assigns an additional penalty weight of $\lambda=25$ to each remote gate. Therefore, we define the cost and reduction metrics as follows:
\begin{equation}
\begin{aligned}
C_0&=C(G_0;P),\\
\Delta C&=C_0-C(G_{\mathrm{out}};P)=\Delta N+\lambda\Delta N_{\mathrm r},\\
R&=\Delta C/C_0,
\end{aligned}
\label{eq:cost-reduction}
\end{equation}
where $C_0>0$ is the input cost, and $\Delta N=N(G_0)-N(G_{\mathrm{out}})$ and $\Delta N_{\mathrm r}=N_{\mathrm r}(G_0;P)-N_{\mathrm r}(G_{\mathrm{out}};P)$ are the signed reductions in total and remote gate counts. The cost reduction $\Delta C$ is measured in cost units, $R$ is reported as a percentage, and $t_{\mathrm{wall}}$ is the measured wall-clock time in minutes.

To aggregate results across the benchmark, we report the macro-average (mean) and median of these reductions. Mean rates average the per-circuit values of $R$ with equal weight, while total reductions sum the per-circuit quantities $\Delta C$, $\Delta N$, or $\Delta N_{\mathrm r}$. In paired comparisons, a ``win,'' ``tie,'' or ``loss'' indicates a lower, equal, or higher final cost relative to the reference strategy. 

\subsection{RQ1: Regional Optimization Configuration}
\label{sec:exp1-block-fitting}
\paragraph{Experimental Design}
To answer RQ1, we first examine how the region-size limit and task timeout affect optimization quality, and then evaluate whether the rules in Section~\ref{sec:static-configuration} select configurations that achieve high optimization quality. Using the settings in Section~\ref{sec:experimental-setup}, we test all 42 combinations of the seven candidate region-size limits and six candidate task timeouts defined in Section~\ref{sec:static-configuration} on each of the 18 circuits, yielding \ExpOneRows\ runs. Each run uses a single uniform-coverage stage to isolate configuration from staged reconstruction. Throughout this experiment, timeout denotes the search time allocated to each regional task.

\begin{figure*}[!t]
\centering
\includegraphics[width=0.98\textwidth]{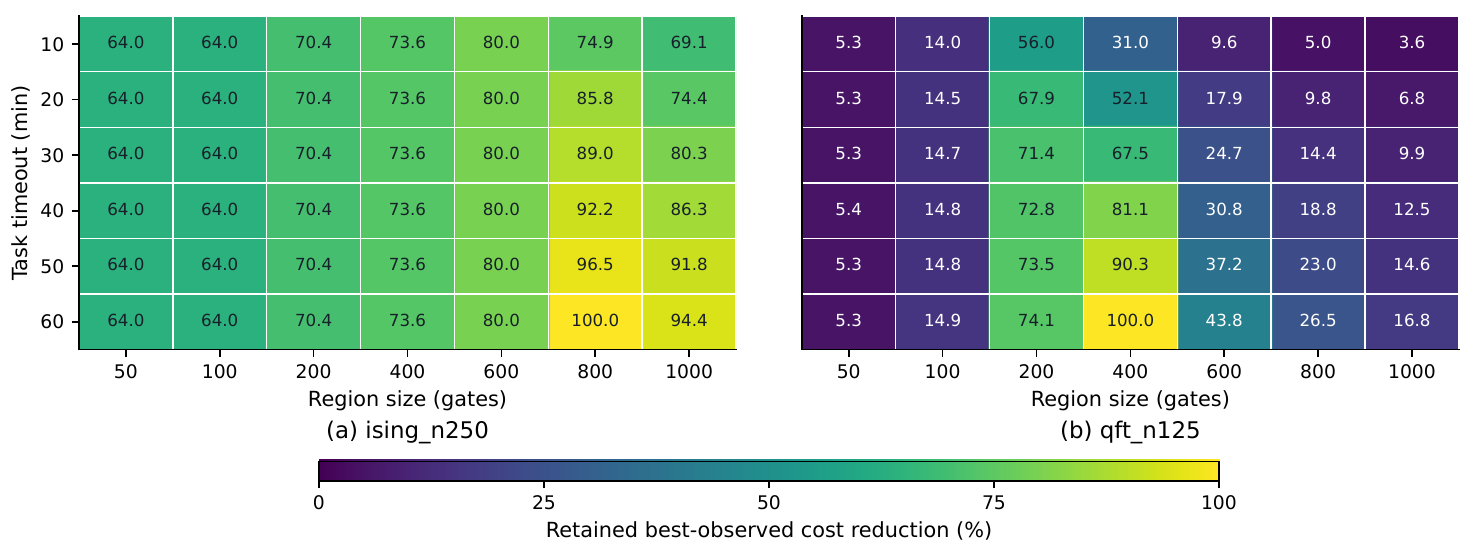}
\caption{Cost reduction across the region-size limits and task timeouts. Cell values and colors give the percentage of each circuit's best reduction across all 42 configurations (yellow = 100\%).}
\label{fig:exp1-response-heatmaps}
\end{figure*}

\paragraph{Results}
\subparagraph{Why the region-size limit and task timeout matter}
Figure~\ref{fig:exp1-response-heatmaps} shows the joint configuration responses of \texttt{ising\_n250} and \texttt{qft\_n125}. Reading across a row reveals the effect of the region-size limit at a fixed task timeout; reading down a column reveals the effect of the task timeout at a fixed limit. The large differences between cells show that configuration can determine how much of the available optimization benefit is recovered.

For \texttt{qft\_n125}, changing the region-size limit at a 60-minute task timeout raises retained reduction from 5.33\% with 50 gates to 100\% with 400 gates, but increasing the limit further to 1,000 gates lowers it to 16.84\%. The gap between 50 and 400 gates is therefore 94.67 percentage points even with the same task timeout. Time also matters substantially: at 400 gates, increasing the timeout from 10 to 60 minutes raises retained reduction from 30.97\% to 100\%. These responses illustrate the need to provide enough context for useful rewrites and enough time to explore it.

The Ising response illustrates why additional time cannot always compensate for an unsuitable region-size limit. For \texttt{ising\_n250}, a 600-gate configuration retains 80.03\% of the best reduction at every tested timeout, whereas an 800-gate configuration reaches 100\% at 60 minutes. Allocating 60 rather than 10 minutes to the 600-gate regions brings no further reduction. Conversely, at 10 minutes the 600-gate configuration outperforms the 800-gate configuration, which retains 74.90\%. Thus, the benefit of a larger context depends on the time available to explore it, and the value of additional time depends on the context being searched. 

\subparagraph{Interpreting regional optimization configuration quality}
We measure how much optimization benefit is preserved by the regional optimization configuration. For each circuit, retention is
\begin{equation}
\text{Retention (\%)}=100\times
\frac{\text{achieved cost reduction}}{\text{reference cost reduction}},
\label{eq:exp1-retention}
\end{equation}
where both reductions are for the same circuit and the reference reduction is positive.
For example, if the reference configuration reduces cost by 100 units and a selected configuration reduces it by 90 units, its retention is 90\%. The reference changes with the choice being assessed, giving three complementary measures.

\emph{Joint retention} evaluates the complete decision: use both the region-size limit and task timeout returned by the rules, and compare the resulting reduction with the largest reduction among all 42 tested configurations. Joint retention therefore indicates how much of the best reduction available with a 60-minute task timeout is preserved when both settings are chosen automatically.

\emph{Size-only retention} evaluates the region-size limit before shortening the task timeout. We fix the limit returned by the size rule, take its best reduction across the six tested timeouts, and compare it with the best reduction over the entire grid. At every selected limit, this best reduction is attained at 60 minutes. 

\emph{Timeout-only retention} then evaluates the benefit retained when shortening the timeout at the selected region-size limit. We compare its reduction at the rule-selected timeout with its best reduction across the six timeouts, again attained at 60 minutes. A value of 95\%, for example, means that the shorter allocation preserves 95\% of the reduction available from a 60-minute search at the same limit. Size-only retention measures the quality of the chosen context, timeout-only retention measures the benefit retained after shortening its exploration, and joint retention measures their combined outcome.

\subparagraph{Combined benefit of the regional optimization configuration rules}
Table~\ref{tab:exp1-block-summary} reports means over the 18 circuits. Grid-best uses each circuit's best observed reduction. Random entries give the expected values when the indicated settings are drawn uniformly from the tested candidates; boldface highlights the proposed rules. The proposed rules retain a mean of \ExpOneJointMean\% of the grid-best cost reduction while reducing the mean task timeout from 60 to \ExpOneTimeMeanMinutes\ minutes, a 48.15\% decrease in allocated search time per task. They thus preserve about nine tenths of the best measured optimization benefit with slightly more than half the maximum task timeout. Compared with random joint selection, mean retention rises from \ExpOneJointRandomMean\% to \ExpOneJointMean\%, an improvement of \ExpOneJointRandomDelta\ percentage points. The proposed configuration exceeds the random expectation on 16 of the 18 circuits and achieves a median retention of \ExpOneJointMedian\%. The size-only and timeout-only rows explain how the two decisions contribute to this combined result.

\begin{table}[!t]
\centering
\normalsize
\setlength{\tabcolsep}{2pt}
\renewcommand{\arraystretch}{0.95}
\caption{Mean task timeout and cost-reduction retention}
\label{tab:exp1-block-summary}
\begin{tabular*}{\columnwidth}{@{\extracolsep{\fill}}llrr@{}}
\toprule
Metric & Configuration & Timeout (min) & Retention \\
\midrule
Joint & Grid-best & 60.00 & 100.00\% \\
 & Proposed & \textbf{31.11} & \textbf{90.17\%} \\
 & Random & 35.00 & 72.65\% \\
\midrule
Size-only & Proposed size & 60.00 & \textbf{95.21\%} \\
 & Fixed: 100 gates & 60.00 & 83.97\% \\
 & Fixed: 400 gates & 60.00 & 83.37\% \\
 & Random size & 60.00 & 77.17\% \\
\midrule
Timeout-only & Proposed timeout & \textbf{31.11} & \textbf{94.81\%} \\
 & Random timeout & 35.00 & 93.17\% \\
\bottomrule
\end{tabular*}
\end{table}

\begin{figure*}[t]
\centering
\includegraphics[width=0.98\textwidth]{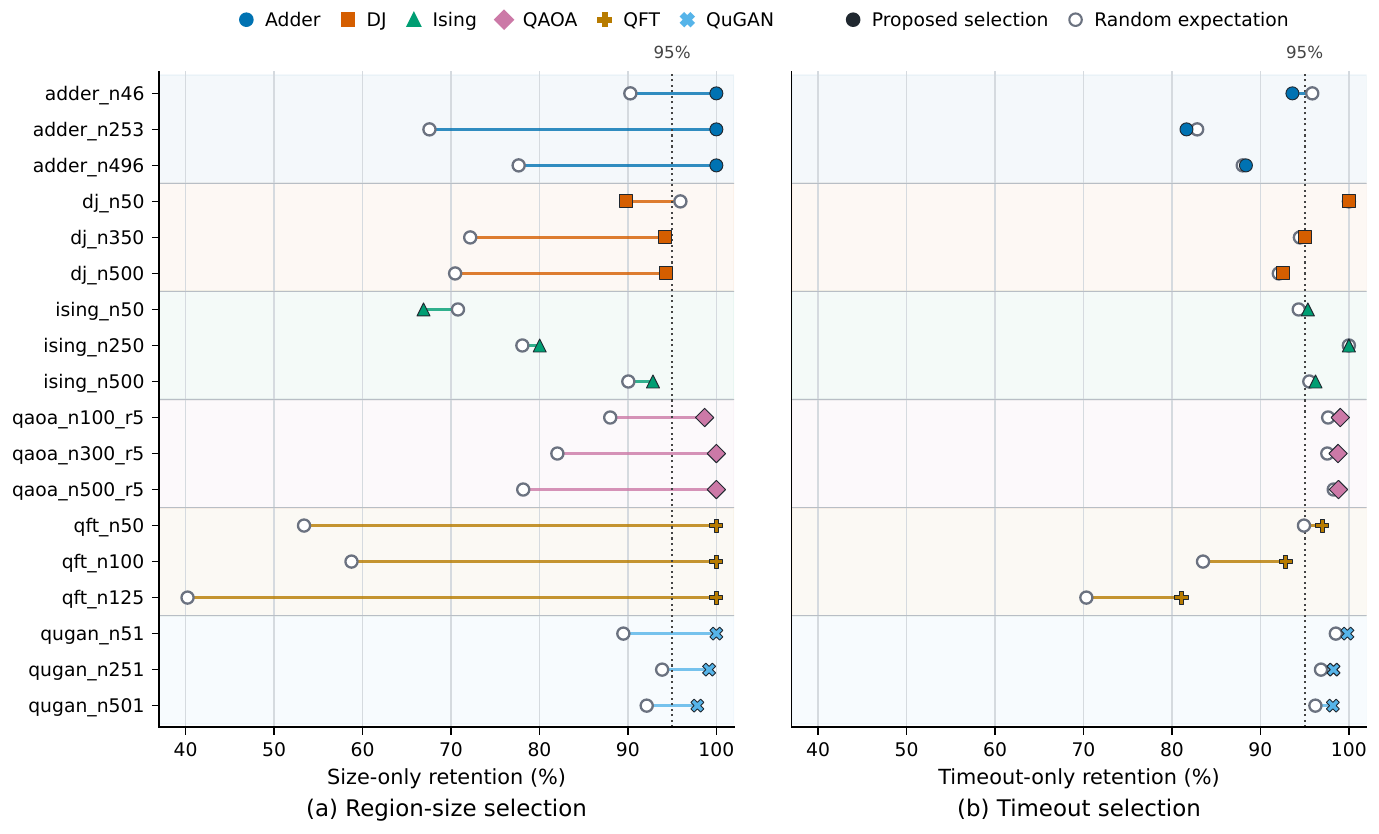}
\caption{Per-circuit cost-reduction retention. In (a), 100\% is the best reduction over the entire grid. In (b), 100\% is the best reduction at the rule-selected region-size limit. Open circles show the expectation under uniform random selection.}
\label{fig:exp1-configuration-retention}
\end{figure*}

\subparagraph{Selecting a productive region-size limit}
The size-only rows of Table~\ref{tab:exp1-block-summary} show that the proposed limit preserves a mean of \ExpOneBlockMean\% of the grid-best reduction before the timeout is shortened. This exceeds the \ExpOneFixedHundredMean\% and \ExpOneFixedFourHundredMean\% retained by fixed limits of 100 and 400 gates, respectively, and the \ExpOneRandomBlockMean\% retained by random region-size limit selection. Figure~\ref{fig:exp1-configuration-retention}(a) compares the rule-selected limit with random selection for each circuit. A filled marker to the right of its open circle indicates higher retention under the rule: the proposed limit exceeds the random expectation on \ExpOneRandomBlockWins\ circuits and retains at least 95\% on \ExpOneBlockGeNinetyFive\ circuits. The three labels ending in \texttt{\_r5} identify the same QAOA instances listed by qubit count in Table~\ref{tab:benchmark-overview}. 

\subparagraph{Preserving improvement with shorter timeouts}
At the selected region-size limits, the timeout rule retains a mean of \ExpOneTimeMean\% of the reduction available at 60 minutes while allocating \ExpOneTimeMeanMinutes\ minutes per task on average. This means that nearly 95\% of the benefit within the chosen contexts is retained after the average timeout is reduced by 48.15\%. Table~\ref{tab:exp1-block-summary} also shows that the rule retains more improvement than random timeout selection, which averages \ExpOneTimeRandomMean\% retention with a longer expected timeout of 35 minutes. Figure~\ref{fig:exp1-configuration-retention}(b) shows that this advantage holds on 14 circuits, with two ties and two losses. The rule therefore improves the balance between allocated time and recovered benefit.

\par\medskip
\begingroup
\setlength{\fboxsep}{6pt}
\setlength{\fboxrule}{0.5pt}
\noindent\fcolorbox{black!35}{black!3}{\parbox{\dimexpr\linewidth-2\fboxsep-2\fboxrule\relax}{\textbf{Answer to RQ1.}
Optimization quality is sensitive to both the region-size limit and task timeout, and additional search time cannot always compensate for an unsuitable region-size limit. The proposed configuration rules balance rewriting context and search-time allocation, preserving most of the measured optimization benefit with shorter task timeouts. They retain a mean of \ExpOneJointMean\% of the grid-best cost reduction while reducing the mean task timeout from 60 to \ExpOneTimeMeanMinutes\ minutes, a 48.15\% decrease. Joint retention also exceeds random configuration by \ExpOneJointRandomDelta\ percentage points.
}}
\endgroup\par\medskip

\subsection{RQ2: Effectiveness of Progressive Optimization}
\label{sec:exp2-staged-ablation}
\paragraph{Experimental Design}
To evaluate progressive optimization, we compare the complete U--B--R workflow with three alternative stage compositions: U, U--B, and U--B--B. Here U denotes uniform coverage, B current-boundary reconstruction, and R remote-gate-centered search. Each subsequent stage constructs its regions from the preceding stage's committed circuit. All compositions use the same inputs, fixed mapping, and rewrite rules. For a composition with $S$ stages, the per-task search timeout is $T/S$.

Comparing U--B--R with U evaluates the overall benefit of progressive optimization. U--B and U--B--B examine one and two boundary-reconstruction passes, respectively, together with the corresponding redistribution of search time. U--B--R and U--B--B use the same first two stage types and the same $T/3$ task timeout, allowing us to compare remote-gate-centered search with repeated boundary reconstruction in the final stage. We measure cost reduction, total and remote gate reductions, and circuit-level wall-clock time over the 18 benchmarks. In Tables~\ref{tab:exp2-summary} and~\ref{tab:exp2-detailed}, $R$ is the cost-reduction rate, $\Delta N_{\mathrm r}$ counts remote gates removed, and $t_{\mathrm{wall}}$ is elapsed time. Entries marked ``Total'' are summed over the benchmark and overbars denote arithmetic means; boldface marks the largest reduction in each column.

\paragraph{Results}
Progressive optimization improves the final circuit cost at similar mean wall-clock time. As shown in Tables~\ref{tab:exp2-summary} and~\ref{tab:exp2-detailed}, U--B--R removes 145,328 cost units and 16,228 quantum gates across the benchmark, exceeding U by 8,980 cost units and 1,155 gates, including 313 remote gates. These additional reductions correspond to 498.89 cost units, 64.17 total gates, and 17.39 remote gates per circuit. The mean cost-reduction rate rises from 24.438\% to 26.765\%, an improvement of 2.327 percentage points, with lower final costs on 14 of the 18 circuits. Mean wall-clock time is 51.398 minutes for U--B--R and 52.000 minutes for U. Thus, the complete workflow obtains larger cost and gate reductions without increasing mean wall-clock time.

\begin{table}[!t]
\centering
\normalsize
\setlength{\tabcolsep}{2pt}
\renewcommand{\arraystretch}{0.95}
\caption{Cost-reduction rates, remote-gate reductions, and runtime by stage sequence}
\label{tab:exp2-summary}
\begin{tabular*}{\columnwidth}{@{\extracolsep{\fill}}lrrrr@{}}
\toprule
Strategy & Mean $R$ & Median $R$ & $\overline{\Delta N_{\mathrm r}}$ & $\overline{t}_{\mathrm{wall}}$ (min) \\
\midrule
U & 24.438\% & 19.961\% & 269.50 & 52.000 \\
U--B & 26.269\% & 22.312\% & 277.72 & 51.401 \\
U--B--B & 26.409\% & 22.757\% & 283.44 & 50.828 \\
U--B--R (ours) & \textbf{26.765\%} & \textbf{23.156\%} & \textbf{286.89} & 51.398 \\
\bottomrule
\end{tabular*}
\end{table}

Boundary reconstruction recovers additional optimization opportunities after uniform search. U--B removes 4,518 more cost units than U and raises the mean reduction rate by 1.831 percentage points, with 13 wins, one tie, and four losses. On \texttt{ising\_n50}, the cost reduction increases from 185 to 263 units, or from 31.145\% to 44.276\%. This result is consistent with reconstructed regions exposing useful gate combinations across the initial uniform boundaries. 

Remote-gate-centered search provides a further benefit beyond repeated boundary reconstruction. Replacing the final B pass with R increases total cost reduction from 143,642 to 145,328 units, a gain of 1,686 units, or 93.67 per circuit. U--B--R outperforms U--B--B on 12 circuits and increases the mean reduction rate by 0.356 percentage points. It also removes 136 additional quantum gates, including 62 remote gates. Under the objective in Equation~\eqref{eq:mixed-cost}, the additional remote-gate penalty reduction contributes 1,550 of these 1,686 cost units, accounting for 91.9\% of the gain. The final stage therefore improves aggregate cost primarily by targeting the remaining communication-weighted operations.

\par\medskip
\begingroup
\setlength{\fboxsep}{6pt}
\setlength{\fboxrule}{0.5pt}
\noindent\fcolorbox{black!35}{black!3}{\parbox{\dimexpr\linewidth-2\fboxsep-2\fboxrule\relax}{\textbf{Answer to RQ2.} 
Progressive optimization achieves additional reductions in circuit cost and remote gates at a mean wall-clock time similar to that of uniform regional search. Across the 18 circuits, the complete workflow removes an additional 8,980 cost units and 313 remote gates, increasing the mean cost-reduction rate by 2.327 percentage points.}}
\endgroup\par\medskip

\begin{table}[!t]
\centering
\normalsize
\setlength{\tabcolsep}{2pt}
\renewcommand{\arraystretch}{0.95}
\caption{Total and mean cost and gate reductions by stage sequence}
\label{tab:exp2-detailed}
\begin{tabular*}{\columnwidth}{@{\extracolsep{\fill}}lrrrr@{}}
\toprule
Strategy & Total $\Delta C$ & Mean $\Delta C$ & Total $\Delta N$ & Mean $\Delta N$ \\
\midrule
U & 136,348 & 7,574.89 & 15,073 & 837.39 \\
U--B & 140,866 & 7,825.89 & 15,891 & 882.83 \\
U--B--B & 143,642 & 7,980.11 & 16,092 & 894.00 \\
U--B--R (ours) & \textbf{145,328} & \textbf{8,073.78} & \textbf{16,228} & \textbf{901.56} \\
\bottomrule
\end{tabular*}
\end{table}

\subsection{RQ3: Comparison with State-of-the-Art DQC Optimization}
\label{sec:exp3-mcquartz-comparison}
\paragraph{Experimental Design}
We compare the complete \qcoord workflow with \mcquartz, the DQC optimizer of Liu et al.~\cite{liu2026dqc}, which combines equivalence-based whole-circuit search with a fixed qubit mapping and a mixed local/remote gate cost. Both methods use the same input circuits, Nam gate set, Quartz equivalence rules, METIS mapping, and cost coefficient $\lambda=25$. 

Following the baseline study, we configure \mcquartz with a 24-hour search timeout for each circuit. \qcoord uses 64 workers and the regional optimization configuration to select the region-size limit $L$ and nominal search-time parameter $T$ for each circuit, with a per-task search timeout of $T/3$. We execute each circuit--method pair once and report the absolute cost reduction $\Delta C$ and reduction rate $R$, together with the measured wall-clock time of \qcoord. Table~\ref{tab:exp3-mcquartz-long-run} lists the per-circuit results. For each circuit, $K$ is the number of QPUs and $C_0$ is the input cost. Each $\Delta C$ entry gives the absolute cost reduction followed by its percentage $R$ in parentheses. Mean and median rows summarize each quantity independently. 

\begin{table*}[!t]
\centering
\caption{Per-circuit comparison of Q-COORD and \mcquartz}
\label{tab:exp3-mcquartz-long-run}
\normalsize
\setlength{\tabcolsep}{3pt}
\renewcommand{\arraystretch}{0.95}
\begin{tabular*}{\textwidth}{@{\extracolsep{\fill}}ccccccc@{}}
\toprule
& & & \multicolumn{2}{c}{Q-COORD (ours)} & \multicolumn{2}{c}{\mcquartz~\cite{liu2026dqc}} \\
\cmidrule(lr){4-5}\cmidrule(lr){6-7}
Circuit & $K$ & $C_0$ & $\Delta C$ ($R$) & $t_{\mathrm{wall}}$ (min) & $\Delta C$ ($R$) & Timeout (min) \\
\midrule
\texttt{adder\_n46} & 2 & 981 & \textbf{127 (12.946\%)}\,\textcolor{red}{\ensuremath{\checkmark}} & 20.12 (\textcolor{red}{$71.6\times$}) & \textbf{127 (12.946\%)}\,\textcolor{red}{\ensuremath{\checkmark}} & 1,440 \\
\texttt{adder\_n253} & 4 & 4,024 & \textbf{148 (3.678\%)}\,\textcolor{red}{\ensuremath{\checkmark}} & 30.30 (\textcolor{red}{$47.5\times$}) & 88 (2.187\%) & 1,440 \\
\texttt{adder\_n496} & 6 & 8,131 & \textbf{378 (4.649\%)}\,\textcolor{red}{\ensuremath{\checkmark}} & 60.43 (\textcolor{red}{$23.8\times$}) & 118 (1.451\%) & 1,440 \\
\texttt{dj\_n50} & 2 & 896 & 545 (60.826\%)\,\phantom{\ensuremath{\checkmark}} & 20.09 (\textcolor{red}{$71.7\times$}) & \textbf{593 (66.183\%)}\,\textcolor{red}{\ensuremath{\checkmark}} & 1,440 \\
\texttt{dj\_n350} & 4 & 9,510 & \textbf{4,953 (52.082\%)}\,\textcolor{red}{\ensuremath{\checkmark}} & 30.26 (\textcolor{red}{$47.6\times$}) & 2,790 (29.338\%) & 1,440 \\
\texttt{dj\_n500} & 6 & 14,951 & \textbf{7,287 (48.739\%)}\,\textcolor{red}{\ensuremath{\checkmark}} & 30.31 (\textcolor{red}{$47.5\times$}) & 3,034 (20.293\%) & 1,440 \\
\texttt{ising\_n50} & 2 & 594 & 278 (46.801\%)\,\phantom{\ensuremath{\checkmark}} & 30.13 (\textcolor{red}{$47.8\times$}) & \textbf{297 (50.000\%)}\,\textcolor{red}{\ensuremath{\checkmark}} & 1,440 \\
\texttt{ising\_n250} & 4 & 2,894 & 767 (26.503\%)\,\phantom{\ensuremath{\checkmark}} & 40.97 (\textcolor{red}{$35.1\times$}) & \textbf{1,330 (45.957\%)}\,\textcolor{red}{\ensuremath{\checkmark}} & 1,440 \\
\texttt{ising\_n500} & 6 & 5,744 & 1,103 (19.203\%)\,\phantom{\ensuremath{\checkmark}} & 41.32 (\textcolor{red}{$34.8\times$}) & \textbf{2,521 (43.889\%)}\,\textcolor{red}{\ensuremath{\checkmark}} & 1,440 \\
\texttt{qaoa\_n100} & 2 & 8,350 & \textbf{1,426 (17.078\%)}\,\textcolor{red}{\ensuremath{\checkmark}} & 30.33 (\textcolor{red}{$47.5\times$}) & 888 (10.635\%) & 1,440 \\
\texttt{qaoa\_n300} & 4 & 22,050 & \textbf{3,296 (14.948\%)}\,\textcolor{red}{\ensuremath{\checkmark}} & 90.71 (\textcolor{red}{$15.9\times$}) & 120 (0.544\%) & 1,440 \\
\texttt{qaoa\_n500} & 6 & 35,750 & \textbf{5,223 (14.610\%)}\,\textcolor{red}{\ensuremath{\checkmark}} & 130.97 (\textcolor{red}{$11.0\times$}) & 72 (0.201\%) & 1,440 \\
\texttt{qft\_n50} & 2 & 37,450 & \textbf{12,670 (33.832\%)}\,\textcolor{red}{\ensuremath{\checkmark}} & 30.51 (\textcolor{red}{$47.2\times$}) & 180 (0.481\%) & 1,440 \\
\texttt{qft\_n100} & 2 & 149,800 & \textbf{58,446 (39.016\%)}\,\textcolor{red}{\ensuremath{\checkmark}} & 41.10 (\textcolor{red}{$35.0\times$}) & 5,185 (3.461\%) & 1,440 \\
\texttt{qft\_n125} & 2 & 234,261 & \textbf{31,472 (13.435\%)}\,\textcolor{red}{\ensuremath{\checkmark}} & 82.57 (\textcolor{red}{$17.4\times$}) & 0 (0.000\%) & 1,440 \\
\texttt{qugan\_n51} & 2 & 3,373 & \textbf{691 (20.486\%)}\,\textcolor{red}{\ensuremath{\checkmark}} & 30.25 (\textcolor{red}{$47.6\times$}) & 640 (18.974\%) & 1,440 \\
\texttt{qugan\_n251} & 4 & 19,973 & \textbf{5,158 (25.825\%)}\,\textcolor{red}{\ensuremath{\checkmark}} & 61.77 (\textcolor{red}{$23.3\times$}) & 936 (4.686\%) & 1,440 \\
\texttt{qugan\_n501} & 6 & 41,898 & \textbf{11,360 (27.113\%)}\,\textcolor{red}{\ensuremath{\checkmark}} & 123.04 (\textcolor{red}{$11.7\times$}) & 408 (0.974\%) & 1,440 \\
\midrule
Mean & -- & -- & 8,073.78 (26.765\%)\,\phantom{\ensuremath{\checkmark}} & 51.40 (\textcolor{red}{$28.0\times$}) & 1,073.72 (17.344\%) & 1,440 \\
Median & -- & -- & 2,361.00 (23.156\%)\,\phantom{\ensuremath{\checkmark}} & 35.74 (\textcolor{red}{$40.3\times$}) & 500.50 (7.661\%) & 1,440 \\
\bottomrule
\end{tabular*}
\par\smallskip
\parbox{\textwidth}{\footnotesize Bold entries with a check mark indicate the larger cost reduction; both are marked for a tie. Each time multiplier is the configured \mcquartz timeout (1,440 min) divided by the Q-COORD wall-clock time in the same row.}
\end{table*}

\paragraph{Results}
\qcoord achieves larger cost reductions than \mcquartz on 13 of the 18 circuits, ties on one, and yields smaller reductions on four. Across the benchmark, it removes 145,328 cost units, compared with 19,327 for \mcquartz, an additional reduction of 126,001 units. The corresponding mean reductions are 8,073.78 and 1,073.72 cost units per circuit, leaving the mean final cost lower by 7,000.06 units. The mean reduction rate increases from 17.344\% to 26.765\%, a gain of 9.421 percentage points; the median increases from 7.661\% to 23.156\%. These results show an improvement in both the absolute amount of cost removed and the reduction rate averaged equally across circuits.

\qcoord outperforms \mcquartz on all nine QAOA, QFT, and QuGAN instances, with substantially greater cost reductions on large-scale circuits. On \texttt{qft\_n100}, it reduces cost by 39.02\%, compared with 3.46\% for \mcquartz. Similarly, the reduction rates reach 14.61\% versus 0.20\% on \texttt{qaoa\_n500} and 27.11\% versus 0.97\% on \texttt{qugan\_n501}. However, \mcquartz achieves larger reductions on all three Ising instances and the smallest DJ instance. The Ising results suggest that bounded regions can limit the sequential context available for rewriting in shallow, wide circuits, consistent with the region-size sensitivity observed in RQ1.

\par\medskip
\begingroup
\setlength{\fboxsep}{6pt}
\setlength{\fboxrule}{0.5pt}
\noindent\fcolorbox{black!35}{black!3}{\parbox{\dimexpr\linewidth-2\fboxsep-2\fboxrule\relax}{\textbf{Answer to RQ3.}
On the evaluated benchmarks, \qcoord achieves better overall optimization quality than \mcquartz, increasing the mean cost-reduction rate from 17.344\% to 26.765\%, a gain of 9.421 percentage points. Its advantage is particularly pronounced on large-scale circuits: on circuits with at least 10,000 gates, \qcoord raises the mean cost-reduction rate from 1.6\% to 22.5\%. Moreover, its mean measured wall-clock time is 51.40 minutes, compared with the 24-hour search timeout used for \mcquartz.}}
\endgroup\par\medskip

\section{Related Work}
\label{sec:related_work}

\textbf{Quantum Circuit Optimization.}
Quantum circuit optimization seeks to reduce circuit costs while preserving computational equivalence. Existing approaches address depth-optimal synthesis~\cite{amy2013meet}, repeat-until-success synthesis~\cite{bocharov2015efficient}, and matroid-based $T$-depth reduction~\cite{amy2014matroid}. Transformation-based approaches employ ZX-diagram rewriting~\cite{kissinger2020pyzx}, parameterized circuit simplification~\cite{nam2018automated}, and compiler optimization passes~\cite{sivarajah2020tket}. Quartz~\cite{xu2022quartz} automatically generates and verifies rewrite rules for cost-guided search, while VOQC~\cite{hietala2021verified} formally verifies circuit transformations in Coq. QUESO~\cite{xu2023synthesizing} synthesizes optimizers using symbolic algebra and probabilistic equivalence testing, and GUOQ~\cite{xu2025guoq} combines rewriting and resynthesis through randomized transformation scheduling. Learning-based approaches guide transformation selection through reinforcement learning~\cite{fosel2021quantum,li2024quarl}. \qcoord builds on Quartz's rule library and application kernel to perform partition-aware optimization through bounded regional searches.

\textbf{Regional Optimization and Parallel Search.}
Regional optimization decomposes circuits into smaller optimization tasks to reduce individual search costs. QFAST~\cite{younis2021qfast} combines circuit-structure search with numerical optimization for synthesis, while QGo~\cite{wu2021qgo} partitions circuits into blocks for resynthesis and composition. A fixed decomposition can separate gates required for the same transformation. Cut-and-meld optimization revisits segment boundaries to recover additional optimization opportunities~\cite{arora2025local}. POPQC~\cite{liu2025popqc} parallelizes segment optimization and provides local-optimality guarantees and \mbox{work--span} bounds.  A unified framework for communication-aware regional optimization and parallel search in DQC remains lacking. \qcoord addresses this gap by integrating regional optimization configuration, progressive regional optimization, and parallel execution and composition under a partition-aware cost objective. Regional optimization configuration selects a region-size limit and a nominal search-time parameter based on circuit size and structural width. Progressive regional optimization combines uniform coverage, current-boundary reconstruction, and remote-gate-centered windows, with each subsequent stage constructing its regions from the preceding stage's optimized circuit. Within each stage, regional searches execute concurrently, and their cost-reducing replacements are composed into an updated circuit.

\textbf{DQC Compilation and Communication Optimization.}
DQC compilation addresses the execution overhead of quantum circuits distributed across multiple QPUs. Existing approaches employ hypergraph partitioning~\cite{andres2019automated}, time-sliced qubit placement~\cite{baker2020time}, and window-based partitioning with gate and qubit teleportation~\cite{nikahd2021automated}. Other studies address heterogeneous networks~\cite{andres2024distributing}, transmission lookahead~\cite{chen2025circuit}, and gate reordering with packet formation~\cite{mengoni2026reordering}. AutoComm~\cite{wu2022autocomm} aggregates communication across gates, QuComm~\cite{wu2023qucomm} optimizes collective communication, and DMapS~\cite{luo2026dmaps} jointly considers remote communication and local SWAP overhead through qubit mapping and routing. These approaches primarily address qubit placement, routing, and communication planning. More closely related to our optimization problem, \mcquartz~\cite{liu2026dqc} combines Quartz-based rewriting with beam search and a mixed cost function that assigns higher weights to remote gates. Both \mcquartz and \qcoord seek lower-cost equivalent circuits under a fixed qubit-to-QPU mapping. Their principal difference lies in search organization: \mcquartz performs whole-circuit search, whereas \qcoord employs region-parallel search with empirical configuration and progressive regional optimization.

\section{Conclusion and Future Work}
\label{sec:conclusion_future_work}

We have presented \qcoord, a region-parallel quantum
circuit optimization framework for DQC.
\qcoord combines empirically derived regional optimization
configuration rules with a three-stage progressive
regional optimization strategy. The framework enables
concurrent regional search and progressively
reconstructs search regions to uncover rewrite
opportunities missed by fixed partitioning,
while preserving circuit equivalence.

We evaluated \qcoord on 18 circuits from six
families. The configuration rules retain an average of 90.17\% of each circuit's grid-best cost reduction while reducing the mean per-task search timeout by nearly half, and progressive optimization eliminates 313 more remote gates and 8,980 additional cost units than uniform regional search at comparable wall-clock time. Overall, \qcoord improves the mean cost-reduction rate over \mcquartz from 17.3\% to 26.8\% in a mean wall-clock time of 51.4 minutes (versus a 24-hour search timeout), with particularly strong advantages on large circuits containing at least 10,000 gates (22.5\% vs.\ 1.6\%).

As for future work, we will investigate adaptive region
construction and search-time allocation based
on optimization progress, as well as joint
optimization of circuit rewriting, qubit mapping,
and communication planning.

\bibliographystyle{IEEEtran}
\bibliography{references}
\end{document}